\documentclass[12pt,onecolumn,journal,a4paper]{IEEEtran}
\usepackage[margin=1.02in,bottom=1.2in,includehead]{geometry}
\usepackage{amsmath,amssymb,booktabs,float}
\usepackage{cite}
\usepackage[hidelinks]{hyperref}
\newtheorem{lemma}{Lemma}
\newtheorem{theorem}{Theorem}
\newtheorem{prop}{Proposition}
\newenvironment{prf}{\begin{IEEEproof}}{\end{IEEEproof}}
\newcommand{\F}{\mathbb F}
\newcommand{\D}{\mathcal D}
\newcommand{\wt}{\operatorname{wt}}
\newcommand{\Tr}{\operatorname{Tr}}
\newcommand{\Span}{\operatorname{span}}
\newcommand{\RM}{\operatorname{RM}}
\newcommand{\ceils}{\lceil\sqrt N\rceil}

\allowdisplaybreaks[2]
\title{Binary Self-Dual Cyclic Codes Beyond the Square-Root Bound with Various Lengths}
\author{Guodong Tang\thanks{Guodong Tang is with the Hubei Key Laboratory of Applied Mathematics, Faculty of Mathematics
and Statistics, Hubei University, Wuhan 430062, China (E-mail: \href{mailto:guodongtanghubu@163.com}{guodongtanghubu@163.com}).}\par}
\date{}
\begin{document}
\maketitle
\begin{abstract}
Several infinite families of binary self-dual cyclic codes with minimum distances above the
square-root bound use lengths of the form $2(2^m-1)$. We construct four infinite families at
pairwise disjoint sets of lengths outside this form and determine their exact minimum distances.
Two families have lengths twice an odd integer, and the other two have lengths four times an odd
integer. We use linear trace equations for the first family and shortened and punctured
Reed--Muller codes for the other three. For each family, we determine when the minimum distance
$d$ exceeds $\lceil\sqrt N\rceil$, where $N$ is the code length. With the auxiliary parameter
fixed, the ratio $d/\sqrt N$ tends to a constant greater than one in each family.
\end{abstract}


\section{Introduction}
Let $\F_q$ denote the finite field with $q$ elements, where $q$ is a prime power. An $[n,k,d]_q$
linear code is a $k$-dimensional subspace of $\F_q^n$ with minimum Hamming distance $d$. For a
linear code $C$, its Euclidean dual is defined by
\[
C^\perp=\{v\in\F_q^n:\langle v,c\rangle=0\text{ for all }c\in C\},
\]
where $\langle v,c\rangle=\sum_{i=0}^{n-1}v_ic_i$. The code $C$ is called self-orthogonal if
$C\subseteq C^\perp$, dual-containing if $C^\perp\subseteq C$, and self-dual if $C=C^\perp$. A
linear code is cyclic if it is invariant under the cyclic shift
$(c_0,\ldots,c_{n-1})\mapsto(c_{n-1},c_0,\ldots,c_{n-2})$. In particular, a binary self-dual
cyclic code must have even length $N$ and dimension $N/2$. For a prescribed even length, an
important problem is to construct such a code with the largest possible minimum distance. Explicit
infinite families with large minimum distances are of particular interest.

Cyclic self-dual codes were studied by Sloane and Thompson~\cite{sloane} in 1983. In 2009, Heijne
and Top~\cite[Th.~1.1]{heijne} gave a construction based on the BCH bound. For any positive
integer $\delta$, their construction produces a binary self-dual cyclic code of length
$N<4\delta^2-2$ and minimum distance $d\ge\delta$. Consequently, there is an infinite family whose
minimum distances have a lower bound of order $\sqrt N/2$. In 2023, Chen~\cite{chen23} obtained a
family with $d\ge\sqrt N-2$. These results suggested that $\sqrt N$ is a natural benchmark for
studying the minimum distances of binary self-dual cyclic codes.

Chen and Ding~\cite{chen} made further progress in 2025. They developed a construction of
self-dual cyclic codes from dual-containing cyclic codes by using a generalization of the
construction of van Lint~\cite{lint}. In particular, for $q=2^s$ and odd $m\ge3$, their
primitive-length construction gives Euclidean self-dual cyclic codes with parameters
\[
[2(q^m-1),q^m-1,d\ge q^{(m+1)/2}-q+1]_q.
\]
For $q=2$, the bound is $2^{(m+1)/2}-1$. Every word of a binary self-dual code is orthogonal to
itself and hence has even weight. Rounding up to the next even integer gives the parameters
\[
[2(2^m-1),2^m-1,d\ge2^{(m+1)/2}]_2.
\]
The lower bound on the minimum distance in the binary case is $\lceil\sqrt{2(2^m-1)}\rceil$. The
nonbinary case gives a stronger relative lower bound for $q\ge4$. Chen and Ding therefore asked in
Open Problem~1 of~\cite{chen} whether there exists an infinite family of binary self-dual cyclic
codes whose guaranteed minimum distances are better than the square-root bound.

Wang, Song, Zheng, Chen and Ding~\cite{wang} answered this question affirmatively in 2026 by
presenting four constructions. Their approach uses self-orthogonal or dual-containing cyclic codes
of length $n=2^m-1$, with defining sets chosen using binary weights, cyclotomic cosets and BCH
codes. For example, one of their constructions for even $m$ has length $2(2^m-1)$ and a minimum
distance bounded below by $2^{m/2+1}-2$ (see Theorem~18 of~\cite{wang}). Other constructions
modify the defining sets or use narrow-sense primitive BCH codes. Thus the four constructions
in~\cite{wang} provide infinite families with distances beyond the square-root benchmark, all at
lengths of the form
\[
N=2(2^m-1).
\]
Subsequent work has improved the distance analysis of these types of codes. Huang, Zhang and
Zhao~\cite{huang} extended the construction of Chen and Ding to cases involving even
multiplicative orders and improved several distance estimates. He~\cite{he} used further
information about cyclotomic cosets and the Roos bound to improve the distance guarantee for a
primitive BCH-based binary construction with odd $m$. Heng and Du~\cite{heng} determined the exact
minimum distances of certain codes from the second construction in~\cite{wang} and improved
several lower bounds for the BCH-based constructions. For example, under the parameter
restrictions of Theorem~1 in~\cite{heng}, the corresponding self-dual cyclic codes have parameters
\[
[2(2^m-1),2^m-1,2^{m/2+1}-2]_2.
\]
They also established the parameters of several short codes.

Several individual binary self-dual cyclic codes at other lengths also exceed the square-root
bound. Chen and Ding~\cite[Th.~10]{chen} constructed codes of length $2n$ from quadratic-residue
codes for primes $n\equiv7\pmod8$. Their general lower bound $\lceil\sqrt n\rceil$ is smaller than
the benchmark for the full length $2n$. Among their examples, however, the $[46,23,8]_2$ and
$[158,79,16]_2$ codes both exceed $\lceil\sqrt{2n}\rceil$. Heng and Du~\cite{heng} also reported a
$[146,73,16]_2$ code.

These examples suggest a natural question. Can one construct infinite families of binary self-dual
cyclic codes at lengths outside $2(2^m-1)$ and determine their exact minimum distances? In
particular, we seek families for which $d>\lceil\sqrt N\rceil$ and the relative gain over $\sqrt
N$ persists as $N$ increases. More precisely, we require
\[
\liminf_{N\to\infty}\frac{d}{\sqrt N}>1.
\]
This condition implies $d>\lceil\sqrt N\rceil$ for all sufficiently large lengths in the family.

We vary both the odd part of the length and the multiplicity of the roots of $x^N-1$. For lengths
twice an odd integer, we use either representatives of nonzero scalar classes in a finite field or
a product of two relatively prime primitive lengths. For lengths four times an odd integer, we use
a primitive length or a product of two primitive lengths as the odd part. In each case, the
constituent codes must satisfy the inclusions required for self-duality while keeping every term
in the distance formula above the desired bound.

Throughout the paper, $N$ and $d$ denote the length and minimum Hamming distance of a binary
self-dual cyclic code, respectively. Put $M_j=2^j-1$ for each positive integer $j$.
Table~\ref{tab:main} gives the parameters for which $d>\lceil\sqrt N\rceil$. Each code has
dimension $N/2$. The proofs also identify the boundary cases where $\sqrt N<d=\lceil\sqrt
N\rceil$.

\begin{table}[H]
\centering
\caption{Four families with $d>\lceil\sqrt N\rceil$ and their exact minimum distances}\label{tab:main}
\small
\begin{tabular}{@{}clll@{}}
\toprule
Family & $N$ & $d$ & $\lim d/\sqrt N$ \\
\midrule
I & $2(q^{2t+1}-1)/(q-1)$ & $2q^t$ & $\sqrt{2(1-1/q)}$\\
II & $4M_{2r+1}$ & $2^{r+2}-4$ & $\sqrt{2}$\\
III & $2M_{2h}M_{2r+1}$ & $2^{r+h+1}-2$ & $(1-2^{-2h})^{-1/2}$\\
IV & $4M_{2h+1}M_{2r+1}$ & $2^{r+h+2}-2^{2h+1}$ & $(1-2^{-(2h+1)})^{-1/2}$\\
\bottomrule
\end{tabular}

\smallskip
\begin{minipage}{.96\linewidth}\footnotesize
In Family I, $q=2^s$ with $s\ge2$ and $t\ge1$. In Family II, $r\ge3$. In Families III and IV,
$h\ge1$ and $\gcd(k,2r+1)=1$. Take $k=2h$ and $r\ge h+2$ in Family III, and $k=2h+1$ and
$r\ge3h+2$ in Family IV. The limits are taken as $t$ or $r$ tends to infinity with $q$ or $h$
fixed where applicable.
\end{minipage}
\end{table}

The following four constructions give the parameters in Table~\ref{tab:main}.
\begin{itemize}
\item We construct a family of length $2(q^{2t+1}-1)/(q-1)$ using the indicator functions of
linear trace equations over $\F_q$. The minimum distance is $2q^t$. The proof uses the two
smallest nonzero weights of generalized Reed--Muller codes and a counting argument over
$\F_q$-subspaces. The proof also covers even multiplicative orders of $2$ modulo the odd part of the length.
\item We construct a family of length $4M_{2r+1}$ with exact minimum distance $2^{r+2}-4$. Its
four constituent codes are obtained by shortening and puncturing binary Reed--Muller codes. Thus
the length is divisible by four, and as $r$ increases the ratio $d/\sqrt N$ tends to $\sqrt 2$.
\item For length $2M_{2h}M_{2r+1}$, we use a sum of products of shortened Reed--Muller codes. The
exact distance of the dual of this sum determines the minimum distance $2^{r+h+1}-2$ of the
self-dual code.
\item For length $4M_{2h+1}M_{2r+1}$, we combine shortened and punctured codes in the same chain.
This gives minimum distance $2^{r+h+2}-2^{2h+1}$. Under the coprimality and size conditions of
Theorem~\ref{th:IV}, the distance exceeds $\lceil\sqrt N\rceil$ exactly when $r\ge3h+2$. The
construction attains the largest possible distance for its fixed middle constituents.
\end{itemize}
The four sets of lengths are pairwise disjoint, and none of them contains an integer of the form
$2M_j$. For every fixed auxiliary parameter, each set contains infinitely many different lengths
and has a limiting ratio $d/\sqrt N$ greater than one.

Section~\ref{sec:tools} recalls the distance formulas for repeated-root cyclic codes and the
properties of Reed--Muller codes used below. Section~\ref{sec:families} presents the four families
and determines their minimum distances. Section~\ref{sec:comp} compares their lengths and gives
numerical examples. Section~\ref{sec:conclusion} concludes the paper.

\section{Preliminaries}\label{sec:tools}
Throughout the paper, all codes are binary unless otherwise specified. We write $d(C)$ for
the minimum Hamming distance of $C$ and set $d(\{0\})=+\infty$.

\subsection{Repeated-Root Cyclic Codes}
For a cyclic code $C$ of length $n$, let $g_C(x)$ be its monic generator polynomial.
Write $g^*(x)=x^{\deg g}g(x^{-1})$ for the reciprocal of a polynomial with constant term one.
The standard duality formula for cyclic codes~\cite{ms} gives
\[
g_C(x)g_{C^\perp}^*(x)=x^n-1.
\]
In particular, $C$ is self-dual if and only if $g_C(x)g_C^*(x)=x^n-1$.

Let $n$ be odd and let $A\subseteq B\subseteq B^\perp$ be cyclic codes of length $n$.
Denote by $\D_2(B)$ and $\D_4(A,B)$ the cyclic codes of lengths $2n$ and $4n$ with
generator polynomials
\begin{equation}\label{lift}
\begin{aligned}
g_{\D_2(B)}(x)&=g_B(x)g_{B^\perp}(x),\\
g_{\D_4(A,B)}(x)&=g_A(x)g_B(x)g_{B^\perp}(x)g_{A^\perp}(x).
\end{aligned}
\end{equation}
Here and below the two ordered lists of constituents are
$(B,B^\perp)$ and $(A,B,B^\perp,A^\perp)$, respectively.

We use the following special cases of the repeated-root distance formula of
Castagnoli et al.~\cite[Lemma~1 and Theorem~1]{cast}. For the length-$2n$ construction,
see also van Lint~\cite{lint} and Chen and Ding~\cite{chen}.
\begin{lemma}\label{lem:lifts}
The codes $\D_2(B)$ and $\D_4(A,B)$ in~\eqref{lift} are binary self-dual cyclic codes
with minimum distances
\begin{align}
d(\D_2(B))&=\min\{d(B),2d(B^\perp)\},\label{two}\\
d(\D_4(A,B))&=\min\{d(A),2d(B),2d(B^\perp),4d(A^\perp)\}.\label{four}
\end{align}
\end{lemma}
For $L=2,4$, number the constituents from $0$ to $L-1$. The zeros of constituent $i$
are precisely the roots of multiplicity greater than $i$ in the corresponding product
in~\eqref{lift}. In this notation, the word construction of Castagnoli et
al.~\cite[eq.~(10)]{cast} associates to a word $v(x)$ of constituent $i$ the word
\begin{equation}\label{eq:word}
w(x)=(x^n-1)^i v(x)^L\bmod (x^{Ln}-1)
\end{equation}
of weight $\wt((x-1)^i)\wt(v)$. The multipliers for $L=2$ and $L=4$ are $(1,2)$
and $(1,2,2,4)$, respectively.

\subsection{Shortened and Punctured Reed--Muller Codes}\label{sec:rm}
Let $\RM(i,k)$ be the binary Reed--Muller code of order $i$ in $k$ variables.
Identify $\F_2^k$ with $\F_{2^k}$ using a fixed binary basis, and index the nonzero
elements by successive powers of a primitive element. Denote by $S_i(k)$ and $P_i(k)$
the codes obtained by shortening and puncturing $\RM(i,k)$ at zero, respectively.
Both are cyclic codes of length $M_k=2^k-1$. In terms of Boolean polynomials $f$
in the chosen coordinates,
\begin{align*}
S_i(k)&=\{(f(x))_{x\in\F_{2^k}^*}:\deg f\le i,\ f(0)=0\},\\
P_i(k)&=\{(f(x))_{x\in\F_{2^k}^*}:\deg f\le i\}.
\end{align*}
Each chain increases with $i$, and $S_i(k)\subseteq P_i(k)$. We use the conventions
$S_0(k)=0$ and $S_k(k)=P_{k-1}(k)=\F_2^{M_k}$.
For $1\le i\le k$ and $0\le j\le k-1$, the classical Reed--Muller parameters and
the duality of shortening and puncturing~\cite{ms} give
\begin{align}
d(S_i(k))&=2^{k-i},& d(P_j(k))&=2^{k-j}-1,\label{rmD}\\
S_j(k)^\perp&=P_{k-1-j}(k),& P_j(k)^\perp&=S_{k-1-j}(k).\label{rmdual}
\end{align}

\section{Four Families of Binary Self-Dual Cyclic Codes}\label{sec:families}
For odd $n$, we use $\D_2$ in~\eqref{two} to obtain the first and third families and $\D_4$
in~\eqref{four} to obtain the second and fourth families. In each case, we identify the constituent
that attains the minimum in the corresponding distance formula. We also give a
word of that weight in the final cyclic code. In these constructions a word of
length $n$ is represented by $v(x)=\sum_{j=0}^{n-1}v_jx^j$. For odd $n$ and
$L\in\{2,4\}$, the exponents $Lj+un$ with $0\le j<n$ and $0\le u<L$
are distinct modulo $Ln$. Indeed, equality of two such exponents modulo $Ln$
first gives $u=u'$ on reduction modulo $L$, since $\gcd(n,L)=1$. It then
gives $j=j'$ on division by $L$. This observation will let us describe the
supports of the words in~\eqref{eq:word} explicitly.

\subsection{The First Family of Codes}\label{sec:first}
The first family has length $2(q^{2t+1}-1)/(q-1)$. We construct its odd-length constituent by
evaluating the indicators of systems of linear trace equations.
Let $q=2^s$ with $s\ge2$, let $t\ge1$, and put
\[
K=\F_{q^{2t+1}},\qquad n=\frac{q^{2t+1}-1}{q-1}.
\]
Fix a primitive element $\alpha$ of $K$ and set $R=\{\alpha^j:0\le j<n\}$. Since $\alpha^n$
has order $q-1$, it generates $\F_q^*$. Writing the exponent of an arbitrary
element of $K^*$ as $j+un$ shows that
\[
K^*=\bigcup_{j=0}^{n-1}\alpha^j\F_q^*.
\]
The union is disjoint, since $\alpha^{j-j'}\in\F_q^*$ implies $n\mid j-j'$.
Thus $R$ contains one representative of each nonzero scalar class. For each
$(t+1)$-dimensional $\F_q$-subspace $U$ of $K$, let $v_U$ be the indicator of $U$ on $R$ in the
displayed order. Define
\begin{equation}\label{traceB}
B=\Span_{\F_2}\{v_U+v_V:\dim U=\dim V=t+1\}.
\end{equation}
These are the even sums of the classical subspace incidence vectors~\cite{ak}. To describe them
entirely by field operations, choose an $\F_q$-basis $a_1,\ldots,a_t$ of the annihilator of $U$
under the nondegenerate trace pairing (see Lidl and Niederreiter~\cite{ln}). Then $v_U$ is the
restriction of
\begin{equation}\label{indicator}
f_U(x)=\prod_{i=1}^t\left(1+\Tr_{K/\F_q}(a_ix)^{q-1}\right).
\end{equation}

In fact, the annihilator has dimension $(2t+1)-(t+1)=t$. The linear forms
$x\mapsto\Tr_{K/\F_q}(a_i x)$ are independent. Any dependence would give
an element $\sum_i\lambda_i a_i$ pairing to zero with every $x\in K$,
so nondegeneracy would imply $\sum_i\lambda_i a_i=0$ and then
$\lambda_1=\cdots=\lambda_t=0$. Their common kernel contains $U$ and has
dimension $2t+1-t=t+1$. Hence it equals $U$. As $z^{q-1}$ is $0$ for
$z=0$ and $1$ for $z\in\F_q^*$, the product in~\eqref{indicator} is the
indicator of this kernel. This gives a construction using only field
operations and linear equations.

\begin{lemma}\label{lem:trace}
The code $B$ is cyclic and self-orthogonal. It satisfies $d(B)=2q^t$ and $d(B^\perp)\ge q^t+1$.
\end{lemma}
\begin{prf}
Let $\sigma$ denote the right cyclic shift. For $1\le j<n$,
\[
(\sigma v_U)_j=v_U(\alpha^{j-1})=1
\ \Longleftrightarrow\ \alpha^{j-1}\in U
\ \Longleftrightarrow\ \alpha^j\in\alpha U.
\]
At $j=0$ the shifted coordinate equals one precisely when $\alpha^{n-1}\in U$.
Multiplication by $\alpha^{-n}\in\F_q^*$ shows that this is equivalent to
$\alpha^{-1}\in U$, or $1\in\alpha U$. Thus $\sigma v_U=v_{\alpha U}$,
including the coordinate indexed by $1$. Since multiplication by $\alpha$
is an invertible $\F_q$-linear map, $\alpha U$ has dimension $t+1$. We get
$\sigma(v_U+v_V)=v_{\alpha U}+v_{\alpha V}\in B$, which proves cyclicity.

For any two $(t+1)$-dimensional $\F_q$-subspaces $U,V$ of $K$, the dimension formula gives
\[
\dim(U\cap V)=2(t+1)-\dim(U+V)\ge 2t+2-(2t+1)=1.
\]
Let $j=\dim(U\cap V)$. As $R$ contains one representative of each nonzero scalar class, we have
\[
|R\cap U\cap V|=\frac{q^j-1}{q-1}=1+q+\cdots+q^{j-1}.
\]
Since $q$ is even, this number is odd. Thus $\langle v_U,v_V\rangle=1$ in $\F_2$. For any three
such subspaces $U,V,W$ we then have
\[
\langle v_U+v_V,v_W\rangle=1+1=0.
\]
The definition of $B$ implies $v_W\in B^\perp$ for every $W$, and hence $B\subseteq B^\perp$.

Take a nonzero word $c\in B$. By~\eqref{traceB}, there are $(t+1)$-dimensional subspaces $U_i,V_i$
such that $c=\sum_i(v_{U_i}+v_{V_i})$. Let
\[
f(x)=\sum_i(f_{U_i}(x)+f_{V_i}(x)),
\]
where $f_U$ is defined in~\eqref{indicator}. Every summand $f_{U_i}+f_{V_i}$ is zero at the origin and is constant
on each class $\lambda\F_q^*$ for $\lambda\in K^*$. Since all its values are binary,
$f(0)=0$ and $c=(f(x))_{x\in R}$. Each nonzero coordinate of $c$ accounts
for exactly $q-1$ nonzero evaluations on $K$. In particular,
\[
0<\wt((f(x))_{x\in K})
=\sum_{j=0}^{n-1}\big|\{\lambda\in\F_q^*:f(\lambda\alpha^j)=1\}\big|
=(q-1)\wt(c).
\]

Choose an $\F_q$-basis of $K$ and identify $K$ with $\F_q^{2t+1}$. If $e_1,\ldots,e_{2t+1}$ is this basis and $x=\sum_j x_j e_j$, then
\[
\Tr_{K/\F_q}(a_i x)=\sum_{j=1}^{2t+1}\Tr_{K/\F_q}(a_i e_j)x_j.
\]
Each of the $t$ factors in~\eqref{indicator} has degree at most $q-1$. Thus $f_U$ has a
polynomial expression of total degree at most $t(q-1)$, and so does $f$. Reducing the powers of
the variables by $X_j^q=X_j$ does not increase the total degree. The evaluation vector of $f$ on
$K$ therefore belongs to $\RM_q(t(q-1),2t+1)$, the generalized Reed--Muller code of order $t(q-1)$
in $2t+1$ variables over $\F_q$.

By the classical minimum-weight theorem of Delsarte, Goethals and MacWilliams~\cite{dgm}, the
minimum nonzero weight of this code is $q^{t+1}$. By the second-weight formulas of Geil, Rolland
and Leducq~\cite{geil,roll,led}, its second nonzero weight is
\[
2(q-1)q^{(2t+1)-t-1}=2(q-1)q^t.
\]
Here the formula for degree less than $q$ in Geil~\cite{geil} applies when $t=1$, and the formula
for a positive multiple of $q-1$ in Rolland~\cite{roll} applies when $t\ge2$. Indeed, for $t\ge2$ we have
$q-1<t(q-1)\le 2t(q-1)$, and the remainder of the order on division by
$q-1$ is zero. Since
$\gcd(q,q-1)=1$ and $q-1>1$, the integer $q^{t+1}$ is not divisible by $q-1$. The weight of the
evaluation vector of $f$ is divisible by $q-1$ and is positive because $c\ne0$. It cannot be the
minimum nonzero weight of the generalized Reed--Muller code. Therefore
\[
(q-1)\wt(c)\ge2(q-1)q^t,\qquad d(B)\ge2q^t.
\]

For the reverse inequality, take
\[
U=\Span_{\F_q}\{e_1,\ldots,e_t,e_{t+1}\},\quad
V=\Span_{\F_q}\{e_1,\ldots,e_t,e_{t+2}\}.
\]
Their intersection is spanned by $e_1,\ldots,e_t$. Since binary addition
cancels the coordinates common to both supports, we have
\begin{align*}
\wt(v_U+v_V)
 &=|R\cap U|+|R\cap V|-2|R\cap U\cap V|\\
 &=2\frac{q^{t+1}-1}{q-1}-2\frac{q^t-1}{q-1}=2q^t.
\end{align*}
This word belongs to $B$ by~\eqref{traceB}, proving $d(B)=2q^t$.

It remains to bound the weight of a nonzero $z\in B^\perp$. Identify its
support $S$ with a subset of $R$. For every pair $U,V$ in~\eqref{traceB},
\[
0=\langle z,v_U+v_V\rangle
 \equiv |S\cap U|+|S\cap V|\pmod 2.
\]
Thus $|S\cap U|$ has the same parity for all $U$ of dimension $t+1$.
Let $a$ count these subspaces, and let $b$ count those containing a fixed
$x\in R$. Any nonzero vector can be mapped to any other by an invertible
$\F_q$-linear transformation, so $b$ is independent of $x$. Counting the pairs
$(x,U)$ with $x\in R\cap U$ gives
\[
a\frac{q^{t+1}-1}{q-1}=nb=b\frac{q^{2t+1}-1}{q-1}.
\]
If the common parity is odd, each $U$ meets $S$. Restricting the same
count to $x\in S$ gives
\[
b|S|=\sum_U |S\cap U|\ge a.
\]
Consequently,
\[
|S|\ge\frac{a}{b}
=\frac{q^{2t+1}-1}{q^{t+1}-1}
=q^t+\frac{q^t-1}{q^{t+1}-1}>q^t.
\]

If the common parity is even, fix $x\in S$. Each of the $b$ subspaces
containing $x$ contains at least one further element of $S$. Let $c_2$
count the subspaces of dimension $t+1$ containing both $x$ and a prescribed
$y\in R\setminus\{x\}$. The vectors $x,y$ are linearly independent over
$\F_q$. For any other $y'\in R\setminus\{x\}$, extend $(x,y)$ and $(x,y')$
to bases of $K$. The map taking the former basis to the latter fixes $x$
and sends $y$ to $y'$. Thus $c_2$ is independent of $y$, and $c_2>0$
because $t+1\ge2$. Counting pairs $(y,U)$ with $x\in U$ and
$y\in (R\cap U)\setminus\{x\}$ gives
\[
(n-1)c_2=b\left(\frac{q^{t+1}-1}{q-1}-1\right).
\]
If we now restrict $y$ to $S\setminus\{x\}$, the count gives
\[
(|S|-1)c_2=\sum_{U\ni x}(|S\cap U|-1)\ge b.
\]
Dividing the two counts yields
\[
|S|-1\ge\frac{b}{c_2}
=\frac{q^{2t+1}-q}{q^{t+1}-q}
=\frac{q^{2t}-1}{q^t-1}=q^t+1.
\]
The even case gives $|S|\ge q^t+2$, while the odd case gives
$|S|\ge q^t+1$ by integrality. Hence $d(B^\perp)\ge q^t+1$.
\end{prf}

\begin{theorem}\label{th:I}
For $B$ in~\eqref{traceB}, $\D_2(B)$ is a binary self-dual cyclic code with parameters
\[
[2n,n,2q^t]_2,\qquad n=(q^{2t+1}-1)/(q-1).
\]
Moreover, $d>\lceil\sqrt{2n}\rceil$.
\end{theorem}
\begin{prf}
By Lemma~\ref{lem:trace}, $B$ is cyclic, $B\subseteq B^\perp$, $d(B)=2q^t$, and $d(B^\perp)\ge
q^t+1$. Also, $n=1+q+\cdots+q^{2t}$ is odd. The inclusion $B\subseteq B^\perp$ gives
$g_{B^\perp}\mid g_B$. The product $g=g_Bg_{B^\perp}$ therefore has
degree $(n-\dim B)+\dim B=n$ and satisfies
\[
gg^*=(g_Bg_{B^\perp}^*)(g_{B^\perp}g_B^*)=(x^n-1)^2=x^{2n}-1.
\]
It generates a cyclic self-dual code of dimension $2n-n=n$. In~\eqref{two},
the second term satisfies $2d(B^\perp)\ge2q^t+2>2q^t$. Hence every nonzero
word of $\D_2(B)$ has weight at least $2q^t$.

Let $v(x)$ represent the explicit sum $v_U+v_V$ constructed in
Lemma~\ref{lem:trace}. Since $g_B\mid v(x)$ and $g_{B^\perp}\mid g_B$,
\[
g_Bg_{B^\perp}\mid g_B^2\mid v(x)^2.
\]
Also $v(x)^2=\sum_{j=0}^{n-1}v_j x^{2j}$ has degree less than $2n$ and
weight $\wt(v)=2q^t$. This supplies a word attaining the lower bound.
To compare the distance with the square-root benchmark, note that
\[
N=2\frac{q^{2t+1}-1}{q-1}
<\frac{2q}{q-1}q^{2t}\le\frac{8}{3}q^{2t}.
\]
Since $q^t\ge4$, we obtain
\[
d-\sqrt N>\left(2-\sqrt{\frac83}\right)q^t
\ge4\left(2-\sqrt{\frac83}\right)>1.
\]
In particular, $d>\lceil\sqrt N\rceil$ for all the specified parameters.
\end{prf}

\subsection{The Second Family of Codes}\label{sec:second}
For the second family, we take $n=2^{2r+1}-1$ and use the four constituents in~\eqref{lift}. Two
consecutive orders of shortened Reed--Muller codes give the required nested pair. Their duals are
punctured Reed--Muller codes by~\eqref{rmdual}.

\begin{theorem}\label{th:II}
Let $r\ge2$, $m=2r+1$, and $n=M_m$. For $A=S_{r-1}(m)$ and $B=S_r(m)$, the binary self-dual cyclic
code $\D_4(A,B)$ has parameters
\[
[4n,2n,2^{r+2}-4]_2.
\]
For $N=4n$, the distance satisfies $d>\sqrt N$ for every $r\ge2$, and $d>\ceils$ if and only if $r\ge3$.
\end{theorem}
\begin{prf}
For $m=2r+1$ we have $m-1-r=r$ and $m-1-(r-1)=r+1$.
The duality formulas~\eqref{rmdual} give
\[
B^\perp=P_{m-1-r}(m)=P_r(m),\quad
A^\perp=P_{m-r}(m)=P_{r+1}(m).
\]
A polynomial of degree at most $r-1$ that is zero at the origin also
satisfies the conditions defining $S_r(m)$. Dropping the condition at
the origin gives $P_r(m)$, and increasing the degree bound gives
$P_{r+1}(m)$. We therefore have
\[
S_{r-1}(m)\subseteq S_r(m)\subseteq P_r(m)\subseteq P_{r+1}(m).
\]
Since $n=2^m-1$ is odd, Lemma~\ref{lem:lifts} shows that $\D_4(A,B)$ is binary, cyclic and
self-dual of length $4n$. More explicitly, the generator $g$ in~\eqref{lift}
contains the two pairs $g_A,g_{A^\perp}$ and $g_B,g_{B^\perp}$. Each pair
has total degree $n$. Pairing each factor with the reciprocal generator
of its dual yields $gg^*=(x^n-1)^4=x^{4n}-1$. Thus the dimension is
$4n-2n=2n$. For the four constituents,~\eqref{rmD} gives
\begin{align*}
d(A)&=2^{m-(r-1)}=2^{r+2},\\
d(B)&=2^{m-r}=2^{r+1},\\
d(B^\perp)&=2^{m-r}-1=2^{r+1}-1,\\
d(A^\perp)&=2^{m-(r+1)}-1=2^r-1.
\end{align*}
Substitution into~\eqref{four} gives
\begin{align*}
d(\D_4(A,B))
&=\min\{2^{r+2},2^{r+2},2^{r+2}-2,2^{r+2}-4\}\\
&=2^{r+2}-4.
\end{align*}
The last term is strictly smaller than the other three. To realize it,
use binary coordinates $z_1,\ldots,z_m$ on $\F_{2^m}$ and take
\[
f(z)=\prod_{j=1}^{r+1}(1+z_j).
\]
This polynomial has degree $r+1$. It equals one precisely when the first
$r+1$ coordinates are zero. The remaining $m-r-1=r$ coordinates can be
chosen freely, so the support on the whole space has size $2^r$ and
contains zero. Deleting the coordinate at zero gives a word $v(x)$
in $P_{r+1}(m)=A^\perp$ of weight $2^r-1$. Taking $L=4$ and $i=3$ in~\eqref{eq:word} gives
\[
w(x)=(1+x^n+x^{2n}+x^{3n})v(x)^4\bmod (x^{4n}-1).
\]
Indeed $(x^n-1)^3=1+x^n+x^{2n}+x^{3n}$ over $\F_2$. The four shifts
occupy the four distinct residue classes modulo $4$, since $n$ is odd.
Thus $w\in\D_4(A,B)$ and $\wt(w)=4(2^r-1)=2^{r+2}-4$.

Put $a=2^r$, where $a\ge4$. The length and minimum distance are $N=8a^2-4$ and $d=4a-4$, respectively. Hence
\[
d^2-N=16a^2-32a+16-(8a^2-4)=8a(a-4)+20>0.
\]
It follows that $d>\sqrt N$. For $r=2$ we have $N=124$ and $d=12=\lceil\sqrt{124}\rceil$. For
$r\ge3$ we have $a\ge8$ and
\[
d-\sqrt N>(4-2\sqrt2)a-4>1.
\]
Thus $d>\lceil\sqrt N\rceil$ if and only if $r\ge3$.
\end{prf}

\subsection{The Third Family of Codes}\label{sec:third}
The third family has length $2M_{2h}M_{2r+1}$. To treat both product lengths, we first
give a distance and duality formula for sums of nested product codes. For binary vectors
$u,v$, the array $u\otimes v$ has entries $u_i v_j$. The code $U\otimes V$ is the
span of these arrays for $u\in U$ and $v\in V$. For relatively prime lengths $a,b$,
we use the coordinate order of Burton and Weldon~\cite{bw}. For $0\le j<ab$, it is given by
\begin{equation}\label{crt}
j\longmapsto(j\bmod a,j\bmod b).
\end{equation}
This ordering identifies a simultaneous shift of the two indices with a cyclic shift.
We use the matrix-product construction of Blackmore and Norton~\cite{bn}
and the exact distance theorem of Hernando, Lally and Ruano~\cite[Th.~2.2]{hlr}.
The following formulation makes the dual indices explicit for the two
different chains used below.

\begin{lemma}\label{lem:chain}
Let $0=X_0\subset X_1\subset\cdots\subset X_l=\F_2^a$ and $Y_1\supseteq\cdots\supseteq Y_l\ne0$ be
chains of codes of lengths $a$ and $b$, respectively. Put $C=\sum_{i=1}^l X_i\otimes Y_i$. Then
\begin{align}
d(C)&=\min_{1\le i\le l} d(X_i)d(Y_i),\label{tensorD}\\
C^\perp&=\sum_{i=1}^l X_{i-1}^\perp\otimes Y_i^\perp.\label{tensorDual}
\end{align}
If the constituents are cyclic and $\gcd(a,b)=1$, then $C$ is cyclic in the order~\eqref{crt}.
\end{lemma}
\begin{prf}
Put $k_i=\dim X_i$. Starting with a basis of $X_1$ and extending it
successively to a basis of each $X_i$ gives vectors $x_1,\ldots,x_a$
such that
\[
X_i=\Span_{\F_2}\{x_1,\ldots,x_{k_i}\}.
\]
For each $1\le j\le a$, put $Z_j=Y_i$ when $k_{i-1}<j\le k_i$. We claim that
\[
C=\left\{\sum_{j=1}^a x_j\otimes y_j:y_j\in Z_j
\text{ for all }j\right\}.
\]
Indeed, in a product from $X_\nu\otimes Y_\nu$ the first factor is a
combination of $x_1,\ldots,x_{k_\nu}$. For $k_{i-1}<j\le k_i$, the vector
$x_j$ can appear in this expansion only if $\nu\ge i$. Its coefficient
row is therefore in $Y_i+\cdots+Y_l=Y_i$. Conversely, $x_j\in X_i$ and
$Z_j=Y_i$ for such a $j$, so every term on the right lies in $C$. The
expression is unique because expansion in the basis $x_1,\ldots,x_a$
is unique in each column. In particular,
\begin{equation}\label{eq:chainDim}
\dim C=\sum_{i=1}^l (k_i-k_{i-1})\dim Y_i.
\end{equation}

Let $H$ be the $a\times a$ matrix with rows $x_1,\ldots,x_a$.
After transposing the array, the preceding description is the
matrix-product code $[Z_1,\ldots,Z_a]H$. The matrix $H$ is invertible,
and $Z_1\supseteq\cdots\supseteq Z_a$. Thus the nested-code distance
theorem of Hernando, Lally and Ruano~\cite[Th.~2.2]{hlr} gives
\[
d(C)=\min_{1\le j\le a}
 d(Z_j)d\big(\Span_{\F_2}\{x_1,\ldots,x_j\}\big).
\]
For $k_{i-1}<j\le k_i$ the first distance is constant, while the second
is nonincreasing because each additional row enlarges the span. Its
smallest value in that interval is $d(X_i)$ at $j=k_i$. Taking the
minimum over the intervals proves~\eqref{tensorD}. For an index $i$
that gives this minimum, choose words $u\in X_i$ and $v\in Y_i$ of
minimum nonzero weight. The support of $u\otimes v$ is the Cartesian
product of their supports, so this word attains the stated distance.

For the dual, the identity
\[
\langle x\otimes y,u\otimes v\rangle
 =\sum_{p=0}^{a-1}\sum_{q=0}^{b-1}x_pu_p y_qv_q
 =\langle x,u\rangle\langle y,v\rangle
\]
shows why the first index on the right side of~\eqref{tensorDual} is
$i-1$. If $\nu<i$, then $X_\nu\subseteq X_{i-1}$, so the first inner
product is zero for factors from $X_\nu$ and $X_{i-1}^\perp$. If
$\nu\ge i$, then $Y_\nu\subseteq Y_i$, so the second inner product is
zero for factors from $Y_\nu$ and $Y_i^\perp$. Hence
\[
\sum_{i=1}^l X_{i-1}^\perp\otimes Y_i^\perp\subseteq C^\perp.
\]

To prove the reverse inclusion, let $x'_1,\ldots,x'_a$ be the dual
basis, so $\langle x_j,x'_p\rangle$ is one for $j=p$ and zero otherwise.
Write $w\in C^\perp$ uniquely as $w=\sum_{p=1}^a x'_p\otimes z_p$.
Fix $j$ with $k_{i-1}<j\le k_i$. For every $y\in Y_i$ the word
$x_j\otimes y$ is in $C$. Thus
\[
0=\langle x_j\otimes y,w\rangle
 =\sum_{p=1}^a\langle x_j,x'_p\rangle\langle y,z_p\rangle
 =\langle y,z_j\rangle.
\]
It follows that $z_j\in Y_i^\perp$. Also $x'_j$ is orthogonal to
$x_1,\ldots,x_{k_{i-1}}$, so $x'_j\in X_{i-1}^\perp$. Hence each
term $x'_j\otimes z_j$ belongs to the indicated sum. This proves
equality in~\eqref{tensorDual}.

Finally, when $\gcd(a,b)=1$, the Chinese remainder theorem makes
\eqref{crt} a bijection. In that order a right shift sends $u\otimes v$
to $(\sigma_a u)\otimes(\sigma_b v)$, where $\sigma_a,\sigma_b$ are
the right shifts on the two factors. If all constituents are cyclic,
each product and therefore their sum is invariant under this shift.
\end{prf}

We now apply this lemma to two chains of shortened Reed--Muller codes.
Let $m=2r+1$, $k\ge2$, $\gcd(k,m)=1$, and $n=M_kM_m$. Since $\gcd(M_k,M_m)=M_{\gcd(k,m)}=1$, the
order~\eqref{crt} applies to the two factors.

\begin{lemma}\label{lem:A}
For $k+1\le b\le m$ define
\begin{equation}\label{eqA}
A=\sum_{i=1}^k S_i(k)\otimes S_{b-i}(m).
\end{equation}
Then $A$ is cyclic of length $n$ and
\begin{align}
A^\perp&=\sum_{i=1}^k P_{i-1}(k)\otimes P_{m+k-b-i}(m),\label{adual}\\
d(A)&=2^{k+m-b},\qquad d(A^\perp)=2^b-1.\label{adist}
\end{align}
If $2b\le k+m-1$, then $A\subseteq A^\perp$.
\end{lemma}
\begin{prf}
Since $k+1\le b\le m$, the indices $b-i$ satisfy $1\le b-i\le m-1$ for $1\le i\le k$. The two
chains in~\eqref{eqA} satisfy
\[
0=S_0(k)\subset S_1(k)\subset\cdots\subset S_k(k)=\F_2^{M_k}
\]
and $S_{b-1}(m)\supseteq S_{b-2}(m)\supseteq\cdots\supseteq S_{b-k}(m)\ne0$. All constituents are
cyclic. By Lemma~\ref{lem:chain}, $A$ is cyclic of length $n=M_kM_m$ and
\[
d(A)=\min_{1\le i\le k}d(S_i(k))d(S_{b-i}(m)).
\]
For every $i$ in this range, substitution from~\eqref{rmD} gives
\[
d(S_i(k))d(S_{b-i}(m))=
2^{k-i}2^{m-b+i}=2^{k+m-b}.
\]
Thus $d(A)=2^{k+m-b}$.

Using~\eqref{tensorDual} and~\eqref{rmdual}, we obtain
\begin{align*}
A^\perp
&=\sum_{i=1}^k S_{i-1}(k)^\perp\otimes S_{b-i}(m)^\perp\\
&=\sum_{i=1}^k P_{k-i}(k)\otimes P_{m-1-b+i}(m).
\end{align*}
To put the first factors in increasing order, set $j=k+1-i$. Then
\[
k-i=j-1,\qquad m-1-b+i=m+k-b-j.
\]
As $i$ runs from $1$ to $k$, $j$ runs from $k$ to $1$. Reversing the
sum gives~\eqref{adual}. The first factors now increase from $P_0(k)$
to $P_{k-1}(k)=\F_2^{M_k}$. In the second factors we have
\[
0\le m-b\le m+k-b-j\le m+k-b-1\le m-2
\]
because $b\le m$ and $b\ge k+1$. Thus the second factors decrease and
are all nonzero. Applying Lemma~\ref{lem:chain} again yields
\begin{align*}
d(A^\perp)
&=\min_{1\le i\le k}d(P_{i-1}(k))d(P_{m+k-b-i}(m))\\
&=\min_{1\le i\le k}(2^{k+1-i}-1)(2^{b-k+i}-1).
\end{align*}
For any $u,v\ge2$, the identity
\begin{equation}\label{ineq}
(u-1)(v-1)=\frac{uv}{2}-1+\frac{(u-2)(v-2)}2
\end{equation}
implies $(u-1)(v-1)\ge uv/2-1$. Setting $u=2^{k+1-i}$ and $v=2^{b-k+i}$ gives
\[
(2^{k+1-i}-1)(2^{b-k+i}-1)\ge 2^b-1.
\]
In fact $uv=2^{b+1}$ is independent of $i$ and $v\ge 2^{b-k+1}\ge4$.
Equality in~\eqref{ineq} after dropping the last term requires $u=2$,
which occurs at $i=k$. The corresponding summand is
\[
P_{k-1}(k)\otimes P_{m-b}(m)=\F_2^{M_k}\otimes P_{m-b}(m).
\]
The first factor contains every unit vector, and the second has minimum
distance $2^{m-(m-b)}-1=2^b-1$. Their product attains the lower bound,
proving $d(A^\perp)=2^b-1$.

Suppose $2b\le k+m-1$. For any $i,j$ with $1\le i,j\le k$, consider two summands $S_i(k)\otimes
S_{b-i}(m)$ and $S_j(k)\otimes S_{b-j}(m)$ of $A$. If $i+j\le k-1$, then
\[
S_j(k)\subseteq P_{k-1-i}(k)=S_i(k)^\perp.
\]
If $i+j\ge k$, then
\[
b-i+b-j\le 2b-k\le m-1,
\qquad
S_{b-j}(m)\subseteq P_{m-1-b+i}(m)=S_{b-i}(m)^\perp.
\]
In either case the inner product of any two tensors from the two summands is zero, because the
inner product of tensors is the product of the two inner products. By linearity $A\subseteq
A^\perp$.
\end{prf}

Taking $k=2h$ and $b=r+h$ gives $2b=k+m-1$. The self-orthogonality condition in Lemma~\ref{lem:A}
is therefore met with equality.
\begin{theorem}\label{th:III}
Let $h\ge1$, $r\ge h+1$, $k=2h$, and $\gcd(k,2r+1)=1$. Take $b=r+h$ in~\eqref{eqA}. Then $\D_2(A)$
is a binary self-dual cyclic code with parameters
\[
[2n,n,2^{r+h+1}-2]_2,\qquad n=M_{2h}M_{2r+1}.
\]
It satisfies $d>\sqrt N$, with $d>\ceils$ exactly when $r\ge h+2$.
\end{theorem}
\begin{prf}
Here $m=2r+1$, $k=2h$, and $b=r+h$. The condition $r\ge h+1$ gives $b\ge2h+1=k+1$ and $b\le m$. Moreover,
\[
2b=2r+2h=k+m-1.
\]
Lemma~\ref{lem:A} shows that $A$ is cyclic and self-orthogonal, and
\[
d(A)=2^{k+m-b}=2^{b+1},
\qquad d(A^\perp)=2^b-1.
\]
By Lemma~\ref{lem:lifts}, $\D_2(A)$ is a binary self-dual cyclic code of length $N=2M_kM_m$, with
minimum distance
\[
d=\min\{d(A),2d(A^\perp)\}
=\min\{2^{b+1},2^{b+1}-2\}
=2^{r+h+1}-2.
\]
We describe the attaining word explicitly. Let $e$ be the unit vector
at index zero of $\F_2^{M_k}$. On the nonzero binary $m$-tuples evaluate
\[
f(z)=\prod_{j=1}^{m-b}(1+z_j).
\]
The evaluation $p$ belongs to $P_{m-b}(m)$. Its support consists of
the nonzero tuples for which the first $m-b$ entries are zero, so
$\wt(p)=2^b-1$. The last summand of~\eqref{adual} contains $e\otimes p$.
Write $v(x)$ for this array in the order~\eqref{crt}. Each index in
the support of $p$ occurs once in the nonzero row, so $\wt(v)=2^b-1$.
By~\eqref{eq:word} the polynomial
\[
w(x)=(1+x^n)v(x)^2\bmod(x^{2n}-1)
\]
represents a word of $\D_2(A)$. The two terms have even and odd
exponents, respectively, also after reduction modulo $x^{2n}-1$.
Consequently $\wt(w)=2(2^b-1)=d$.

Put $T=2^{r+h+1}$. Then
\[
N=T^2(1-2^{-2h})(1-2^{-m}),\qquad d=T-2.
\]
For $0<x<1$, the inequality $(1-x/2)^2>1-x$ gives $\sqrt{1-x}<1-x/2$. Hence
\[
\sqrt N<T\sqrt{1-2^{-2h}}
<T(1-2^{-2h-1})=T-2^{r-h}.
\]
Since $r\ge h+1$, we have
\[
d-\sqrt N>2^{r-h}-2\ge0.
\]
If $r\ge h+2$, the right side is at least two, so $d>\lceil\sqrt N\rceil$. If $r=h+1$, set
$Q=2^{2h}$. Then $N=2(Q-1)(8Q-1)$ and $d=4Q-2$. We obtain
\[
N-(d-1)^2=2(Q-1)(8Q-1)-(4Q-3)^2=6Q-7>0.
\]
Since $N<d^2$ has already been proved, $d-1<\sqrt N<d$ in this case. Thus $d=\lceil\sqrt N\rceil$,
as required.
\end{prf}

For $h=1$ the first factor has length three and $\gcd(2,2r+1)=1$ always holds. Writing $E$ for the
binary even-weight code of length three gives
\[
A=E\otimes S_r(m)+\F_2^3\otimes S_{r-1}(m)
=\{(u,v,w)\in S_r(m)^3:u+v+w\in S_{r-1}(m)\}.
\]
Indeed $S_1(2)=E$, since a nonzero linear form on $\F_2^2$ has weight
two on the three nonzero vectors and these forms span a code of
dimension two. Every triple in $E\otimes S_r(m)$ has row sum zero,
and every triple in $\F_2^3\otimes S_{r-1}(m)$ has row sum in $S_{r-1}(m)$.
Conversely, if $u,v,w\in S_r(m)$ and $u+v+w\in S_{r-1}(m)$, write
\[
(u,v,w)=(u,0,u)+(0,v,v)+(0,0,u+v+w).
\]
The first two triples are in the first product and the last is in the
second. This verifies the row description before applying~\eqref{crt}. This gives length $6(2^{2r+1}-1)$ and
distance $2^{r+2}-2$ for every $r\ge2$.

\subsection{The Fourth Family of Codes}\label{sec:fourth}
For the fourth family, let $h\ge1$, $r\ge h+2$, $k=2h+1$, $m=2r+1$ and $\gcd(k,m)=1$. Put $b=r+h$
and $n=M_kM_m$. We use the code $A$ of~\eqref{eqA} as the first constituent of a code of length
$4n$. To obtain a cyclic code $B$ satisfying $A\subseteq B\subseteq B^\perp$, we switch from
shortened to punctured codes after the first $h$ terms of the chain in the first factor. Define
$X_0=0$ and
\begin{equation}\label{xchain}
X_i=\begin{cases}
S_i(k)&1\le i\le h,\\
P_{i-1}(k)&h+1\le i\le k,
\end{cases}
\qquad B=\sum_{i=1}^k X_i\otimes S_{b+1-i}(m).
\end{equation}
The orders in the first chain are chosen so that duality reverses the
chain. To check the transition from $i=h$ to $i=h+1$, observe that
\[
X_h=S_h(k)\subset P_h(k)=X_{h+1}.
\]
The inclusion is strict because the all-one word is in $P_h(k)$ and
each word of $S_h(k)$ has even weight. Indeed $h<k$, so each monomial
of positive degree at most $h$ has even weight on the nonzero vectors,
and the condition at zero excludes the constant term. Within each of
the two ranges the orders increase by one, with last term
$X_k=P_{k-1}(k)=\F_2^{M_k}$. For the second factors, $r\ge h+2$ gives
\[
b-k=r-h-1\ge1,\quad m-b=r-h+1\ge3.
\]
Thus $k+1\le b\le m$ as required in Lemma~\ref{lem:A}, and the orders
in~\eqref{xchain} satisfy $2\le b+1-k\le b+1-i\le b\le m-3$.
For
$1\le i\le h$, we have $k-i\ge h+1$ and
\[
X_i^\perp=S_i(k)^\perp=P_{k-1-i}(k)=X_{k-i}.
\]
For $h+1\le i\le k$, we have $0\le k-i\le h$ and
\[
X_i^\perp=P_{i-1}(k)^\perp=S_{k-i}(k)=X_{k-i}.
\]
This identity also holds for $i=0$ because $X_0=0$. Consequently the first chain in~\eqref{xchain}
is reversed under duality.

\begin{lemma}\label{lem:B}
The cyclic code $B$ satisfies $A\subseteq B\subseteq B^\perp$ and
\[
B^\perp=\sum_{i=1}^k X_i\otimes P_{b+1-i}(m),\qquad
d(B)=2^{b+1},\qquad d(B^\perp)=2^{b+1}-2^{2h}.
\]
\end{lemma}
\begin{prf}
The chains in~\eqref{xchain} meet the conditions of Lemma~\ref{lem:chain}. Since $\gcd(M_k,M_m)=1$
and all the constituents are cyclic, $B$ is a cyclic code of length $n$.

To verify $A\subseteq B$, consider the $i$th summand of $A$. For $1\le i\le h$, the equality
$X_i=S_i(k)$ and the inclusion $S_{b-i}(m)\subseteq S_{b+1-i}(m)$ give
\[
S_i(k)\otimes S_{b-i}(m)\subseteq X_i\otimes S_{b+1-i}(m).
\]
For $h+1\le i\le k-1$, we use
\[
S_i(k)\subseteq P_i(k)=X_{i+1},\qquad
S_{b-i}(m)=S_{b+1-(i+1)}(m).
\]
Thus the $i$th summand of $A$ is contained in the $(i+1)$st summand of $B$. For $i=k$,
$S_k(k)=X_k$ and $S_{b-k}(m)\subseteq S_{b+1-k}(m)$. Hence every summand of $A$ is contained in
$B$, proving $A\subseteq B$.

By Lemma~\ref{lem:chain}, $X_i^\perp=X_{k-i}$, and~\eqref{rmdual},
\begin{align*}
B^\perp
&=\sum_{i=1}^k X_{i-1}^\perp\otimes S_{b+1-i}(m)^\perp\\
&=\sum_{i=1}^k X_{k+1-i}\otimes P_{m-b-2+i}(m).
\end{align*}
With $j=k+1-i$, the order of the punctured code in the second factor is
\[
m-b-2+i=m+k-b-1-j=(2b+2)-b-1-j=b+1-j.
\]
As $j$ runs through $1,\ldots,k$ in reverse order, we obtain
\[
B^\perp=\sum_{j=1}^k X_j\otimes P_{b+1-j}(m).
\]
For each $j$, passing from $S_{b+1-j}(m)$ to $P_{b+1-j}(m)$ removes
the condition that the polynomial be zero at the origin. Therefore
\[
X_j\otimes S_{b+1-j}(m)\subseteq X_j\otimes P_{b+1-j}(m).
\]
Adding these inclusions gives $B\subseteq B^\perp$. Together with
$A\subseteq B$ and the reversal of inclusion under duality, this yields
the full chain $A\subseteq B\subseteq B^\perp\subseteq A^\perp$.

By~\eqref{tensorD},
\begin{align*}
d(B)&=\min_{1\le i\le k}d(X_i)d(S_{b+1-i}(m)),\\
d(B^\perp)&=\min_{1\le i\le k}d(X_i)d(P_{b+1-i}(m)).
\end{align*}
For $1\le i\le h$, we have $X_i=S_i(k)$. Using $k=2h+1$, $m=2r+1$ and $b=r+h$, formulas~\eqref{rmD} give
\begin{align*}
d(X_i)d(S_{b+1-i}(m))
&=2^{k-i}2^{r-h+i}=2^{b+1},\\
d(X_i)d(P_{b+1-i}(m))
&=2^{k-i}(2^{r-h+i}-1)=2^{b+1}-2^{k-i}.
\end{align*}
The second product is smallest when $i=1$, where it is $2^{b+1}-2^{2h}$.

For $h+1\le i\le k$, we have $X_i=P_{i-1}(k)$ and
\[
d(X_i)=2^{k+1-i}-1.
\]
Put $u=2^{k+1-i}$ and $v=2^{r-h+i}$. Then $u,v\ge2$ and $uv=2^{b+2}$. The two distance products are
\begin{align*}
d(X_i)d(S_{b+1-i}(m))&=(u-1)v,\\
d(X_i)d(P_{b+1-i}(m))&=(u-1)(v-1).
\end{align*}
To compare these products with those for $i\le h$, write
\begin{align*}
(u-1)v&=\frac{uv}{2}+\frac{(u-2)v}{2}
       =2^{b+1}+\frac{(u-2)v}{2},\\
(u-1)(v-1)&=\frac{uv}{2}-1+\frac{(u-2)(v-2)}2
       =2^{b+1}-1+\frac{(u-2)(v-2)}2.
\end{align*}
Both remainders are nonnegative and both are zero at $i=k$, where $u=2$.
Thus the minimum over $h+1\le i\le k$ is $2^{b+1}$ for $B$ and
$2^{b+1}-1$ for $B^\perp$. For $B$ the same value $2^{b+1}$ occurs
throughout $1\le i\le h$. For $B^\perp$ the term at $i=1$ in the
first range is smaller, since $2^{2h}>1$. Taking the minimum over
the whole chain proves
\[
d(B)=2^{b+1},\qquad d(B^\perp)=2^{b+1}-2^{2h}.
\]
In particular, the minimum of $B^\perp$ is attained by a tensor product of minimum-weight words of
$X_1$ and $P_b(m)$.
\end{prf}

\begin{theorem}\label{th:IV}
Let $h\ge1$, $r\ge h+2$ and $\gcd(2h+1,2r+1)=1$. For $A,B$ in~\eqref{eqA} and~\eqref{xchain}, the
binary self-dual cyclic code $\D_4(A,B)$ has parameters
\[
[4n,2n,2^{r+h+2}-2^{2h+1}]_2,\qquad n=M_{2h+1}M_{2r+1}.
\]
Within this domain, $d>\sqrt N$ holds if and only if $r\ge3h+2$. In that case $d>\ceils$.
\end{theorem}
\begin{prf}
Lemma~\ref{lem:B} gives the chain $A\subseteq B\subseteq B^\perp\subseteq A^\perp$. All four codes
are cyclic of odd length $n$. Hence $\D_4(A,B)$ is a binary self-dual cyclic code of length $4n$
by Lemma~\ref{lem:lifts}. Since $k+m=2b+2$, Lemmas~\ref{lem:A} and~\ref{lem:B} give
\begin{align*}
d(A)&=2^{b+2},& d(B)&=2^{b+1},\\
d(B^\perp)&=2^{b+1}-2^{2h},& d(A^\perp)&=2^b-1.
\end{align*}
Set $T=2^{b+2}=2^{r+h+2}$. Formula~\eqref{four} becomes
\[
d=\min\{T,T,T-2^{2h+1},T-4\}.
\]
Since $h\ge1$, we have $2^{2h+1}\ge8>4$. Thus $d=T-2^{2h+1}$. To exhibit a word of this weight, use
the term $X_1\otimes P_b(m)=S_1(k)\otimes P_b(m)$ of $B^\perp$.
Let $u$ be the evaluation of $z_1$ on the nonzero binary $k$-tuples
and let $p$ be the evaluation of $\prod_{j=1}^b(1+y_j)$ on the nonzero
binary $m$-tuples. The first function is zero at the origin, and its
support has $2^{k-1}$ elements. The second function equals one on the
$2^{m-b}$ tuples with $y_1=\cdots=y_b=0$, including the origin. Hence
\begin{align*}
\wt(u\otimes p)
 &=2^{k-1}(2^{m-b}-1)\\
 &=2^{2h}(2^{r-h+1}-1)=2^{b+1}-2^{2h}.
\end{align*}
Let $v(x)$ represent this product in the order~\eqref{crt}. Since
$B^\perp$ is constituent $2$ when numbering from zero,~\eqref{eq:word}
gives a word of $\D_4(A,B)$ represented by
\[
w(x)=(1+x^{2n})v(x)^4\bmod(x^{4n}-1).
\]
Here $(x^n-1)^2=1+x^{2n}$. The two sets of exponents are congruent
to $0$ and $2$ modulo $4$, respectively. Thus
$\wt(w)=2\wt(v)=2^{b+2}-2^{2h+1}$, as claimed.

To determine when this distance exceeds the square-root bound, we express the length as
\[
N=4(2^k-1)(2^m-1)=T^2(1-2^{-k})(1-2^{-m}).
\]
Suppose $r\ge3h+2$. Since $0<2^{-k}<1$, the inequality
$\sqrt{1-x}<1-x/2$ used in Theorem~\ref{th:III} and the identity
$T2^{-k-1}=2^{r+h+2-(2h+1)-1}=2^{r-h}$ give
\[
\sqrt N<T\sqrt{1-2^{-k}}<T(1-2^{-k-1})=T-2^{r-h}.
\]
Subtracting this estimate from $d=T-2^{2h+1}$ and using
$r-h\ge2h+2$ gives
\[
d-\sqrt N>2^{r-h}-2^{2h+1}\ge2^{2h+1}.
\]
This proves $d>\lceil\sqrt N\rceil$.

Conversely, suppose $r<3h+2$. If $r=3h+1$, then $m=6h+3=3(2h+1)=3k$, contradicting $\gcd(k,m)=1$.
Thus it suffices to consider $h+2\le r\le3h$. In this range $m>k$ and $h-r-1\ge-(2h+1)=-k$. Hence
\[
\frac{d}{T}=1-2^{h-r-1}\le1-2^{-k}.
\]
On the other hand, $m>k$ gives $1-2^{-m}>1-2^{-k}>0$. Accordingly,
\[
\frac{\sqrt N}{T}=\sqrt{(1-2^{-k})(1-2^{-m})}>1-2^{-k}.
\]
Thus $d<\sqrt N$ when $r\le3h$. This completes the proof of both assertions.
\end{prf}

For $h=1$ and $r=5$, the first three codes $X_i$ have parameters $[7,3,4]_2$,
$[7,4,3]_2$ and $[7,7,1]_2$. The four entries in~\eqref{four} are $256,256,248,252$,
so the distance is $248$. For every admissible pair $(h,r)$, the third term
$2d(B^\perp)$ determines the distance in Theorem~\ref{th:IV}. This observation
gives an optimality statement when the two middle constituents are fixed.

\begin{prop}\label{prop:opt}
Fix a nonzero self-orthogonal cyclic code $B$ of odd length $n$.
For any cyclic subcode $A$ of $B$, the distance of $\D_4(A,B)$ is at most
$2d(B^\perp)$. Equality holds if and only if
\[
d(A)\ge 2d(B^\perp),\qquad 2d(A^\perp)\ge d(B^\perp).
\]
In particular, the choice of $A$ in Theorem~\ref{th:IV} gives the largest possible
distance for its fixed middle constituents $B,B^\perp$.
\end{prop}
\begin{prf}
Since $B\subseteq B^\perp$, we have $d(B)\ge d(B^\perp)$. Thus~\eqref{four} reduces to
\[
d(\D_4(A,B))=\min\{d(A),2d(B^\perp),4d(A^\perp)\}.
\]
In particular $2d(B^\perp)$ is an upper bound independent of $A$.
If equality holds, neither $d(A)$ nor $4d(A^\perp)$ can be smaller
than $2d(B^\perp)$. This gives the two necessary inequalities.
Conversely, if those inequalities hold, each of the outer terms is
at least the middle term. The minimum is then $2d(B^\perp)$.

For the codes of Theorem~\ref{th:IV}, the differences from the two
required thresholds are
\begin{align*}
d(A)-2d(B^\perp)
 &=2^{b+2}-2(2^{b+1}-2^{2h})=2^{2h+1},\\
2d(A^\perp)-d(B^\perp)
 &=2(2^b-1)-(2^{b+1}-2^{2h})=2^{2h}-2.
\end{align*}
Both are positive for $h\ge1$. Thus this $A$ attains the upper bound
among all cyclic subcodes of the specified $B$. The comparison fixes
$B$ and $B^\perp$ and varies only the outer pair $A,A^\perp$.
\end{prf}

\section{Length Comparisons and Examples}\label{sec:comp}
\begin{prop}\label{prop:disjoint}
The four sets of lengths in Table~\ref{tab:main} are pairwise disjoint. None contains a length
$2M_j$. Each family contains infinitely many lengths for each fixed choice of its auxiliary
parameter, where applicable. The limits of $d/\sqrt N$ are given in Table~\ref{tab:main}.
\end{prop}
\begin{prf}
In Families I and III, the length is twice an odd integer. In Families II and IV, it is four times
an odd integer. Thus we need only compare the odd parts within each pair. The odd part in Family
II satisfies $M_{2r+1}\equiv3\pmod4$. In Family IV both $k$ and $m$ are at least two, so
$M_kM_m\equiv(-1)^2\equiv1\pmod4$. This separates Families II and IV.

For Family I, the odd part has the binary expression
\[
1+2^s+2^{2s}+\cdots+2^{2ts}.
\]
Since $s\ge2$, no two adjacent bits are both one. In Family III, $k=2h$ and $m=2r+1\ge k+2$, so
\[
M_kM_m=2^{k+m}-2^m-2^k+1
\equiv 1+3\cdot2^k\pmod{2^{k+2}}.
\]
Indeed both terms containing $2^m$ are zero modulo $2^{k+2}$, and
$-2^k\equiv 3\cdot 2^k\pmod{2^{k+2}}$. The least nonnegative residue is
$1+2^k+2^{k+1}$ because $k\ge2$. Thus bits $k$ and $k+1$ of $M_kM_m$ are both one, with the least significant bit numbered zero.
This separates Families I and III and proves pairwise disjointness.

Every odd part of Family I or III is greater than one and congruent to one modulo four. We have
$M_j\equiv3\pmod4$ for every $j\ge2$, and $M_1=1$. Thus neither Family I nor III contains a length
$2M_j$. The lengths in Families II and IV are all divisible by four and consequently cannot equal
$2M_j$.

With fixed $q$, arbitrarily large $t$ give different lengths in Family I. The same holds for
Family II as $r$ increases. For Families III and IV with fixed $h$, let $k=2h$ or $k=2h+1$,
respectively, and choose $r=ak$ with $a$ ranging over all sufficiently large positive integers.
Since $\gcd(k,2ak+1)=1$, all the coprimality and size conditions hold, and the lengths tend to
infinity.

For Family I, divide the numerator and denominator of $d^2/N$ by
$q^{2t+1}$ after multiplying by $q-1$. This gives
\[
\frac{d}{\sqrt N}=\sqrt{\frac{2(1-1/q)}{1-q^{-(2t+1)}}}
\longrightarrow\sqrt{2(1-1/q)}.
\]
For Family II, factor $2^{r+2}$ out of $d=2^{r+2}-4$ and
$2^{2r+3}$ out of $N=4(2^{2r+1}-1)$. It follows that
\[
\frac{d}{\sqrt N}=\frac{\sqrt2(1-2^{-r})}{\sqrt{1-2^{-(2r+1)}}}
\longrightarrow\sqrt2.
\]
For Family III, divide $d$ and $\sqrt N$ by $2^{r+h+1}$ as in
Theorem~\ref{th:III}. With $h$ fixed this yields
\[
\frac{d}{\sqrt N}=
\frac{1-2^{-(r+h)}}{\sqrt{(1-2^{-2h})(1-2^{-(2r+1)})}}
\longrightarrow(1-2^{-2h})^{-1/2}.
\]
For Family IV, the corresponding power is $2^{r+h+2}$, and the
subtracted term in the normalized distance is $2^{2h+1}/2^{r+h+2}$.
We obtain
\[
\frac{d}{\sqrt N}=
\frac{1-2^{h-r-1}}{\sqrt{(1-2^{-(2h+1)})(1-2^{-(2r+1)})}}
\longrightarrow(1-2^{-(2h+1)})^{-1/2}.
\]
Each limit is greater than one, under the conditions in Table~\ref{tab:main}.
\end{prf}

The distinction concerns length sets. It does not establish inequivalence to every known code at
an individual length. For instance, at $q=8,t=1$, Family I has the same parameters as the
length-$146$ example of Heng and Du~\cite{heng}. For binary codes, Chen and
Ding~\cite[Th.~5]{chen} consider odd parts dividing $2^j-1$ for odd $j$. Our proof of
Theorem~\ref{th:I} also applies when $s$ is even. Indeed, $\operatorname{ord}_{n}(2)=s(2t+1)$ in
Family I. To see this, let $e=\operatorname{ord}_n(2)$. Since
$n\mid 2^{s(2t+1)}-1$, we have $e\mid s(2t+1)$. If this were a proper
divisor, we would have $e\le s(2t+1)/2$. But $n\mid 2^e-1$ would imply
\[
n\le 2^e-1<q^{(2t+1)/2}<q^{2t}<1+q+\cdots+q^{2t}=n,
\]
a contradiction. Thus the order is even for even $s$.

In Table~\ref{tab:ex} the constituent dimensions are listed in the
order of the factors in~\eqref{lift}. For example, take $h=1$ and $r=3$
in Family III. We have $k=2$, $m=7$ and $b=4$. The two shortened codes
in the first factor have dimensions $2$ and $3$. Counting the squarefree
monomials of positive degree at most $3$ and $2$, respectively, gives
\[
\dim S_3(7)=7+21+35=63,\quad \dim S_2(7)=7+21=28.
\]
Formula~\eqref{eq:chainDim} therefore gives
\[
\dim A=2\cdot63+(3-2)\cdot28=154,\quad
\dim A^\perp=3\cdot127-154=227.
\]
The two terms in~\eqref{two} are $32$ and $2(16-1)=30$. This yields
the $[762,381,30]_2$ code in the table.

\begin{table}[H]
\centering
\caption{Parameters and constituent dimensions of the four families}\label{tab:ex}
\small
\begin{tabular}{@{}clrrrrl@{}}
\toprule
Family & Parameters & $N$ & $N/2$ & $d$ & $\ceils$ & Dimensions \\
\midrule
I & $(q,t)=(4,1)$ & 42&21&8&7& $9,12$\\
I & $(8,1)$ &146&73&16&13& $27,46$\\
I & $(16,1)$ &546&273&32&24& $81,192$\\
I & $(4,2)$ &682&341&32&27& $145,196$\\
\midrule
II & $r=3$&508&254&28&23& $28,63,64,99$\\
II & $r=4$&2044&1022&60&46& $129,255,256,382$\\
\midrule
III & $(h,r)=(1,3)$&762&381&30&28& $154,227$\\
III & $(2,4)$&15330&7665&126&124& $3615,4050$\\
\midrule
IV & $(h,r)=(1,5)$&57316&28658&248&240& $4983,7161,7168,9346$\\
IV & $(1,6)$&229348&114674&504&479& $20514,28665,28672,36823$\\
\bottomrule
\end{tabular}
\end{table}

For an independent check of Table~\ref{tab:ex}, we computed generator
polynomials over $\F_2$. If the cyclic shifts of polynomials $v_1,\ldots,v_s$
span a constituent of length $n$, its monic generator is
\[
\gcd(x^n-1,v_1(x),\ldots,v_s(x)).
\]
In Family I we fixed one subspace $U_0$ and used the words $v_U+v_{U_0}$.
They span $B$ since $v_U+v_V=(v_U+v_{U_0})+(v_V+v_{U_0})$.
For the shortened codes we evaluated the nonconstant squarefree
monomials up to the prescribed degree. We obtained the punctured codes
by duality. For a product of two cyclic codes of coprime lengths, every
pair of individual shifts is a simultaneous shift in~\eqref{crt} by the
Chinese remainder theorem. Thus the shifts of the tensor of the two
generators span the product. We used one such tensor per summand of
each sum of products.

For the product $g$ of the constituent
generators, we verified $\deg g=N/2$ and $g(x)g^*(x)=x^N-1$, where $g^*(x)=x^{\deg g}g(x^{-1})$.
We also constructed a word of the claimed weight in each example and checked its divisibility by
$g$. For the length-$42$ code, we enumerated all $2^{21}-1$ nonzero words. The lower bounds for
all four families follow from the proofs in Section~\ref{sec:families}.

\section{Conclusion}\label{sec:conclusion}
We constructed four infinite families of binary self-dual cyclic codes and determined their exact
minimum distances. Their lengths are pairwise disjoint across the four families and lie outside
the form $2(2^m-1)$. For the parameters in Table~\ref{tab:main}, all four families satisfy
$d>\lceil\sqrt N\rceil$. For fixed auxiliary parameters, the limiting values of $d/\sqrt N$ are
strictly greater than one. The first family uses linear trace equations. The other three use
shortened and punctured Reed--Muller codes, with the two product constructions allowing both
factors of the odd part of the length to vary.

\end{document}